\documentclass{l4dc2026}

\usepackage{times}
\usepackage{comment}

\DeclareMathOperator{\col}{col}
\DeclareMathOperator{\rank}{rank}
\DeclareMathOperator{\im}{im}
\DeclareMathOperator{\diag}{diag}
\DeclareMathOperator{\real}{Re}

\newcommand{\T}{\mathbb{T}}                 
\newcommand{\R}{\mathbb{R}}
\newcommand{\C}{\mathbb{C}}
\newcommand{\Z}{\mathbb{Z}}
\newcommand{\Sys}{\mathbf{S}}               
\newcommand{\Beh}{\mathcal{B}}              
\newcommand{\Ros}{R}                        
\newcommand{\Circ}{\mathcal{C}_{N}}       
\newcommand{\Hd}{\mathcal{H}_{N}}         
\newcommand{\bu}{\mathbf{u}}
\newcommand{\by}{\mathbf{y}}
\newcommand{\bw}{\mathbf{w}}
\newcommand{\dd}{\mathrm{d}}                
\newcommand{\jj}{\mathrm{j}}                

\newtheorem{assumption}{Assumption}
\newtheorem{problem}{Problem}

\title[A Periodic Fundamental Lemma and Exact Input Reconstruction]{A Periodic Fundamental Lemma and Exact Input Reconstruction}

\coltauthor{%
 \Name{Enno Breukelman} \Email{cebre@kth.se}\\
 \Name{Henrik Sandberg} \Email{hsan@kth.se}\\
 \addr Department of Decision and Control Systems, KTH Royal Institute of Technology, Stockholm, Sweden%
}

\begin{document}

\maketitle

\begin{abstract}%
We study the reconstruction of the unknown input of a discrete-time linear time-invariant system from its output. 
An invariant zero on the unit circle renders the input nonunique even for bounded signals, irrespective of how much output is measured. 
We show that this obstruction is removed, except at finitely many frequencies, if the signals are periodic with a known period. 
With the discrete Fourier transform, the periodic behavior splits into independent components, one per sampled frequency. 
A periodic counterpart of Willems’ fundamental lemma then represents all periodic trajectories by the cyclic shifts of a few recorded periods if and only if a rank condition on the data holds. 
Without a parametric model, one input period is reconstructed exactly from one output period if and only if no invariant zero lies at a sampled frequency, a condition verifiable from data.
\end{abstract}


\section{Introduction}

Reconstructing the unknown input of a discrete-time linear time-invariant (LTI) system from its measured output, known as left inversion, is central to fault estimation and attack detection.
Reconstruction limits are determined by the invariant zeros of the LTI system: with an unknown initial state, exact reconstruction in finite time, possibly with a delay, requires all zeros at the origin \citep{sanjeevini_minimal-delay_2019}, and asymptotic reconstruction by a causal and stable left inverse requires them strictly inside the unit circle \citep{moylan_stable_1977}.
Zeros outside the unit circle can be handled by stable inversion with an infinite preview of future outputs \citep{zou_preview-based_1999}.
Zeros on the unit circle are the most difficult case: even for bounded signals, they render the input nonunique, irrespective of how much past or future output is measured.

In adversarial settings, such as attacks on cyber-physical systems, zero-dynamics attacks (ZDAs) drive the system along an output-nulling direction and thus remain invisible in the measured output \citep{teixeira_attack_2012,pasqualetti_attack_2013}.
To disrupt the system, a ZDA exploits a zero outside the unit circle, so its input and state grow unboundedly \citep{teixeira_attack_2012}.
In practice, however, diverging signals saturate actuators or violate safety limits, and the attack ceases to be stealthy.
To avoid this, \citet{kanellopoulos_persistent_2026} proposed a persistent attack that periodically alternates unstable zero dynamics with optimal state transfers, keeping the state bounded and the output below a prescribed threshold indefinitely.
This attack repeats with a fixed period, and we show that, if the period is known, its input is reconstructed exactly from one output period, although the output stays below the threshold.
More generally, periodic inputs arise in situations beyond security, for instance as disturbances in rotating machinery and repetitive processes, or as excitation signals in frequency-domain experiments.

In this paper, we show that if input and output are periodic with a known period $N$, which can be estimated from the spectrum of the measured output, one input period is determined exactly by one output period unless a zero lies at one of the $N$ sampled frequencies of the discrete Fourier transform (DFT) on the unit circle.
In particular, nonminimum-phase zeros, on which ZDAs rely, and zeros on the unit circle except at those $N$ points pose no obstruction.
Additionally, no parametric model is required: a periodic counterpart of Willems' fundamental lemma \citep{willems_note_2005} represents all periodic trajectories by the cyclic shifts of a few recorded periods.
We focus on noise-free data, which characterizes the fundamental limits of reconstruction under known periodicity.

\paragraph{Contributions.}
\begin{enumerate}\setlength{\itemsep}{0pt}\setlength{\topsep}{2pt}\setlength{\parsep}{0pt} 
  \item \emph{Frequency decomposition:} the periodic behavior splits over the $N$ sampled frequencies, which enables a reconstruction based on fast Fourier transforms (FFTs).
  \item \emph{A periodic fundamental lemma:} a necessary and sufficient input-output rank condition under which the cyclic shifts of the data span all periodic trajectories, valid also for poles at the sampled frequencies, such as integrators.
  \item \emph{Exact periodic reconstruction:} a necessary and sufficient zero condition that excludes only the $N$ sampled frequencies and is verifiable from data.
\end{enumerate}

\section{Related Work}\label{sec:related}

\paragraph{Model-based inversion.}
Left inverses have been studied since the late 1960s \citep{sain_invertibility_1969}.
Zeros on the unit circle are generally regarded as intractable, since the reconstruction error does not decay \citep{damato_adaptive_2012}.
Prior knowledge of the input has been used to handle such zeros only for restricted input classes and with a model:
\citet{naderi_unbiased_2019} estimate step and ramp inputs of square systems with zeros on the unit circle except at $z=1$,
\citet{damato_adaptive_2012} fit an approximate finite impulse response inverse at known input frequencies,
and \citet{chauvin_periodic_2012} estimate the Fourier coefficients of periodic inputs of continuous-time periodic systems with an asymptotic observer.
In contrast, we consider arbitrary periodic inputs of known period, reconstruct them exactly from one output period without a parametric model, and characterize this by a necessary and sufficient zero condition verifiable from data.

\paragraph{Data-driven inversion.}
Exact data-driven reconstruction is possible for any left-invertible system if past inputs and outputs are known \citep{mishra_data-driven_2023,eun_data-driven_2023}, which replace the knowledge of the initial state.
Without them, reconstruction is in general only asymptotic; for the estimator of \citet{breukelman_data-driven_2026}, it converges if and only if all invariant zeros lie inside the unit circle.
In learning control, the input achieving a desired output can be learned frequency by frequency over repeated trials \citep{de_rozario_data-driven_2019}; we instead recover an unknown input from one output period.
Other related methods rely on offline state data \citep{disaro_data-driven_2024,fattore_data-driven_2026,celi_data-driven_2022}.
We need neither state data nor initial conditions, only periodic data and the known period.

\paragraph{Periodic data and the fundamental lemma.}
Willems' fundamental lemma \citep{willems_note_2005} represents all trajectories of a controllable system on a window of any length by a Hankel matrix of one recorded trajectory whose input is persistently exciting of sufficiently high order, and \citet{van_waarde_willems_2020} extend it to several data sets that are only collectively persistently exciting.
A joint input-output rank condition is necessary and sufficient for this representation for windows longer than the lag \citep{markovsky_identifiability_2023}.
In periodic steady state, the output DFT equals the frequency response times the input DFT without a transient term, which frequency-domain identification exploits \citep{pintelon_system_2012}.
Closest to our work, \citet{meijer_frequency-domain_2023,meijer_frequency-domain_2026} formulate the fundamental lemma for such steady-state spectra, with a sufficient condition on the input spectrum and for windows of arbitrary finite length.
We instead consider one full period, use the cyclic shifts of periodic data, and give a necessary and sufficient joint condition.

\paragraph{Notation.}
Let $\T := \{z\in\C : |z| = 1\}$ denote the unit circle and $\ell_\infty(\Z)$ the space of bounded two-sided sequences.
We write $\col(\cdot)$ for vertical stacking, $M^\dagger$ for the pseudo-inverse and $M^*$ for the conjugate transpose of $M$.
For a subspace $V$ of $\R^k$ or $\C^k$, we write $\dim_\R V$ and $\dim_\C V$ for its dimension over $\R$ and over $\C$, respectively.
Let $\jj := \sqrt{-1}$ and, for an integer $N\geq 1$, $\omega_N := e^{2\pi\jj/N}\in\T$, such that $\{\omega_N^\nu\}_{\nu=0}^{N-1}$ are the $N$-th roots of unity.
The superscript $\dd$ marks recorded data.

\section{Problem Setting}\label{sec:setting}

Consider the discrete-time LTI system
\begin{equation}\label{eq:sys}
  \Sys:\quad
  \left\{
  \begin{aligned}
    x_{k+1} &= A x_k + B u_k, \\
    y_k &= C x_k + D u_k,
  \end{aligned}
  \right.
\end{equation}
with state $x_k\in\R^n$, input $u_k\in\R^m$, output $y_k\in\R^p$, real matrices $A,B,C,D$ of appropriate dimensions, and transfer function $P(z) = C(zI-A)^{-1}B + D$.
We make the following assumption on $\Sys$.
\begin{assumption}\label{ass:sys}
  The realization~\eqref{eq:sys} of $\Sys$ is minimal, i.e., controllable and observable, and $P(z)$ is left-invertible, i.e., $\rank P(z) = m$ for almost all $z\in\C$.
\end{assumption}
%
Next, we call $z_0\in\C$ an \emph{invariant zero} of $\Sys$ if the Rosenbrock system matrix
\begin{equation}\label{eq:rosenbrock}
  \Ros(z) := \begin{bmatrix} A - zI & B \\ C & D \end{bmatrix}
\end{equation}
drops below its normal rank $n+m$ at $z = z_0$.
Under the minimality of Assumption~\ref{ass:sys}, the invariant zeros coincide with the transmission zeros of $P$, defined via its Smith--McMillan form \citep{macfarlane_poles_1976}; if $z_0$ is not a pole of $P$, this means $\rank P(z_0) < m$.
In the multivariable case, a zero may coincide with a pole, e.g., $z_0 = 1$ for $P(z) = \diag\big(1/(z-1),\, (z-1)/z\big)$, where $P(z_0)$ is undefined but $\Ros(z_0)$ loses rank.

\subsection{Zeros on the unit circle}

The following standard fact, stated for completeness, shows that zeros on $\T$ obstruct exact reconstruction even for bounded signals, which motivates the periodic setting.

\begin{proposition}[Zeros on the unit circle]\label{prop:unit-circle}
  Let Assumption~\ref{ass:sys} hold and let $z_0\in\T$ be an invariant zero of $\Sys$.
  Then there exists a bounded input $u^\circ\in\ell_\infty(\Z)$, $u^\circ\not\equiv 0$, of the form $u^\circ_k = \real(v z_0^k)$, that produces the output $y\equiv 0$.
  Consequently, no estimator $\hat u_k = f(y_{-\infty:\infty})$ reconstructs every input in $\ell_\infty(\Z)$ exactly.
\end{proposition}

\begin{proof}
  Since $z_0$ is a zero, $\Ros(z_0)$ has a kernel vector $\col(w,v)\neq 0$, i.e., $(A-z_0I)w + Bv = 0$ and $Cw + Dv = 0$.
  If $v=0$, then $Aw = z_0 w$ and $Cw = 0$ with $w\neq 0$, contradicting observability; hence $v\neq 0$.
  It follows that $x_k = w z_0^k$, $u_k = v z_0^k$ satisfies~\eqref{eq:sys} with $y_k = (Cw+Dv)z_0^k = 0$.
  Since $(A,B,C,D)$ are real, the real and imaginary parts of this trajectory are real trajectories with zero output, and as $v\neq 0$, at least one of them has a nonzero input $u^\circ$, of the stated form since $\operatorname{Im}(vz_0^k) = \real(-\jj v z_0^k)$.
  As $|z_0| = 1$, the chosen trajectory is bounded.
  By linearity, $u$ and $u + u^\circ$ produce the same output and hence the same estimate, so at least one of them is not reconstructed exactly.
\end{proof}

The ambiguous input $u^\circ$ is invisible in the entire output sequence, so exact reconstruction on $\ell_\infty(\Z)$ is impossible for every measurement pattern, and the error along $u^\circ$ decays neither in time nor with additional preview.
As we show in Section~\ref{sec:reconstruction}, assuming that input and output are periodic removes this obstruction except at finitely many frequencies.

\subsection{Periodic trajectories}
Fixing a period $N$, a vector
$\bu = \col(u_0,\dots,u_{N-1})\in\R^{mN}$
is interpreted as one period of an $N$-periodic input signal, and
$\by = \col(y_0,\dots,y_{N-1})\in\R^{pN}$
as one period of the output.

\begin{definition}[Periodic behavior]\label{def:periodic-behavior}
  We call a pair $\col(\bu,\by)$ a \emph{compatible period-$N$ trajectory} of~\eqref{eq:sys} if there exist states $x_0,\dots,x_{N-1}\in\R^n$ satisfying~\eqref{eq:sys} for $k = 0,\dots,N-1$ such that the closing condition
  \begin{equation}\label{eq:beh-closing}
    x_{N} = x_0
  \end{equation}
  holds.
  The set of all compatible pairs is denoted by $\Beh_{N}\subseteq\R^{(m+p)N}$ and called the \emph{periodic behavior} of~\eqref{eq:sys}.
\end{definition}
Equations~\eqref{eq:sys} and~\eqref{eq:beh-closing} are homogeneous linear equations in $(x_0,\dots,x_{N-1},\bu,\by)$, and $\Beh_{N}$ is the projection of their solution space onto $(\bu,\by)$; hence, $\Beh_{N}$ is a linear subspace.


\begin{remark}\label{rem:periodic}
The closing condition is not restrictive: if the signals $u$ and $y$ of~\eqref{eq:sys} are $N$-periodic, i.e., $u_{k+N} = u_k$ and $y_{k+N} = y_k$ for all $k\in\Z$, then by observability the state is a linear function of finitely many input and output samples and hence also $N$-periodic, so that every period of $(u,y)$ is an element of $\Beh_{N}$.
However, periodicity of only the input or only the output does \emph{not} in general imply the closing condition, even under minimality.
\end{remark}

\subsection{Problem statement}
In the following, we assume that the system matrices $(A, B, C, D)$ are not available.
Instead, $l$ compatible period-$N$ trajectories $\col(\bu_i^\dd,\by_i^\dd)\in\Beh_{N}$, $i=1,\dots,l$, have been recorded offline in periodic steady state, e.g., of a frequency sweep.
If $\Sys$ is not asymptotically stable, they can be recorded in closed loop with a stabilizing LTI controller and an $N$-periodic reference; in periodic steady state, $u$ and $y$ are then both $N$-periodic and hence compatible by Remark~\ref{rem:periodic}.
We then state the problem of input reconstruction as follows:

\begin{problem}[Data-driven periodic input reconstruction]\label{prob:dd-periodic}
  The model of $\Sys$ is unknown. Using only the recorded trajectories $\col(\bu_i^\dd,\by_i^\dd)$, $i=1,\dots,l$, and one measured output period $\by$ of an unknown trajectory $\col(\bu,\by)\in\Beh_{N}$, determine conditions under which the input period $\bu$ is uniquely determined, and reconstruct it without using the model parameters.
\end{problem}
%

\section{Frequency Decomposition of the Periodic Behavior}\label{sec:frequency}
We describe the periodic behavior with the DFT, which splits it into $N$ independent components, one per sampled frequency.
Throughout, a hat denotes the DFT coefficients of one period,
\begin{equation}\label{eq:beh-dft}
  \hat u_\nu := \sum_{k=0}^{N-1} u_k z_\nu^{-k},
  \qquad \nu = 0,\dots,N-1,
\end{equation}
where $z_\nu := \omega_{N}^\nu = e^{2\pi\jj\nu/N}$ are the $N$ \emph{sampled frequencies} on $\T$.
The coefficient $\hat u_\nu\in\C^m$ is the amplitude of the frequency $z_\nu$ in $\bu$, and $\hat x_\nu$, $\hat y_\nu$ are defined analogously; the inverse transform is $u_k = \frac{1}{N}\sum_{\nu}\hat u_\nu z_\nu^k$.

Since these coefficients are complex even for real signals, we also admit complex periodic trajectories: let $\Beh_{N}^\C\subseteq\C^{(m+p)N}$ denote the set defined as in Definition~\ref{def:periodic-behavior}, with $\bu$, $\by$ and the states $x_k\in\C^n$ complex.
As~\eqref{eq:sys} and~\eqref{eq:beh-closing} are linear with real coefficients, the real and imaginary parts of a complex solution, states included, are again solutions, and vice versa, so that, with $\bw := \col(\bu,\by)$,
\begin{equation}\label{eq:beh-complexification}
  \Beh_{N}^\C = \{\bw_{\mathrm{r}} + \jj\bw_{\mathrm{i}} : \bw_{\mathrm{r}},\bw_{\mathrm{i}}\in\Beh_{N}\}.
\end{equation}
Thus $\Beh_{N}^\C$ is the complexification of $\Beh_{N}$: a basis of $\Beh_{N}$ spans $\Beh_{N}^\C$ and, being real, remains linearly independent over $\C$, so $\dim_\R\Beh_{N} = \dim_\C\Beh_{N}^\C$ \citep[Section 9.4]{axler_linear_2015}.
To transform the state equation in~\eqref{eq:sys}, we need the DFT coefficients of the shifted sequence $x_1,\allowbreak\dots,\allowbreak x_{N}$.
Shifting the summation index by one gives
\begin{equation}\label{eq:beh-shift}
  \sum_{k=0}^{N-1} x_{k+1} z_\nu^{-k}
  = z_\nu \sum_{k=1}^{N} x_k z_\nu^{-k}
  = z_\nu \Big( \sum_{k=1}^{N-1} x_k z_\nu^{-k} + x_{N} z_\nu^{-N} \Big)
  = z_\nu \hat x_\nu .
\end{equation}
Since $x_{N} = x_0$ by~\eqref{eq:beh-closing} and $z_\nu^{-N} = 1$, the last summand replaces the missing one for $k=0$.
What leaves the period at its end re-enters at its beginning, so a shift leaves no boundary term and only multiplies each coefficient by $z_\nu$, or by $z_\nu^s$ for a shift by $s$ samples.
With the Rosenbrock matrix~\eqref{eq:rosenbrock}, the transformed equations~\eqref{eq:sys} read
\begin{equation}\label{eq:beh-rosenbrock}
  \Ros(z_\nu)\begin{bmatrix}\hat x_\nu\\ \hat u_\nu\end{bmatrix}
  = \begin{bmatrix} 0 \\ \hat y_\nu \end{bmatrix}.
\end{equation}
This is the Rosenbrock relation of the $z$-transform, restricted to the $N$ sampled frequencies and without initial-condition terms, which~\eqref{eq:beh-closing} removes.
For each $\nu$, define the \emph{frequency behavior} ${\Beh_\nu\subseteq\C^{m+p}}$ as the set of all $\col(\hat u,\hat y)$ for which some $\hat x\in\C^n$ satisfies~\eqref{eq:beh-rosenbrock} at $z_\nu$.

\begin{lemma}[Frequency decomposition]\label{lem:beh-decomposition}
  Under Assumption~\ref{ass:sys}, the following hold:
  \begin{enumerate}
    \item $\col(\bu,\by)\in\Beh_{N}^\C$ if and only if $\col(\hat u_\nu,\hat y_\nu)\in\Beh_\nu$ for all $\nu$;
    \item $\dim_\C\Beh_\nu = m$ for every $\nu$;
    \item $\dim_\R\Beh_{N} = mN$.
  \end{enumerate}
\end{lemma}

\begin{proof}
  1.: By definition, $\col(\bu,\by)\in\Beh_{N}^\C$ if and only if there exists a state sequence satisfying~\eqref{eq:sys} for $k = 0,\dots,N-1$ and~\eqref{eq:beh-closing}.
  Since the DFT is invertible and, by~\eqref{eq:beh-shift}, maps these equations to~\eqref{eq:beh-rosenbrock}, this holds if and only if for every $\nu$ there exists $\hat x_\nu$ satisfying~\eqref{eq:beh-rosenbrock}, i.e., $\col(\hat u_\nu,\hat y_\nu)\in\Beh_\nu$.

  2.: Fix $\nu$. Equation~\eqref{eq:beh-rosenbrock} is equivalent to
  \begin{equation}\label{eq:beh-kernel}
    \begin{bmatrix} A - z_\nu I & B & 0 \\ C & D & -I_p \end{bmatrix}
    \begin{bmatrix} \hat x_\nu \\ \hat u_\nu \\ \hat y_\nu \end{bmatrix} = 0.
  \end{equation}
  By controllability, $\rank\begin{bmatrix}A - zI & B\end{bmatrix} = n$ for all $z\in\C$, and together with the block $-I_p$, the matrix in~\eqref{eq:beh-kernel} has full row rank $n+p$.
  As it has $n+m+p$ columns, its kernel is an $m$-dimensional subspace of $\C^{n+m+p}$.
  The frequency behavior $\Beh_\nu$ is the image of this kernel under the projection onto $\col(\hat u_\nu,\hat y_\nu)$.
  This projection is injective on the kernel: $\hat u_\nu = 0$ and $\hat y_\nu = 0$ give $(A - z_\nu I)\hat x_\nu = 0$ and $C\hat x_\nu = 0$, hence $\hat x_\nu = 0$ by observability.
  Thus $\dim_\C\Beh_\nu = m$.

  3.: The DFT is an invertible linear map, which by 1.\ maps $\Beh_{N}^\C$ onto $\Beh_0\times\dots\times\Beh_{N-1}$.
  Thus, by 2.\ and~\eqref{eq:beh-complexification}, $\dim_\R\Beh_{N} = \dim_\C\Beh_{N}^\C = mN$.
\end{proof}
%

In words, the sampled frequencies do not interact.
A periodic trajectory is a superposition of $N$ independent components, each constrained by $\Ros(z_\nu)$ and carrying $m$ degrees of freedom.
Questions about $\Beh_{N}$, such as whether data span it or whether it contains a nonzero input with zero output, therefore reduce to $N$ questions about subspaces of $\C^{m+p}$.

\subsection{Poles at sampled frequencies}\label{sec:poles}
Assume now that $z_\nu$ is an eigenvalue of $A$ with geometric multiplicity $\gamma$, as for instance with an integrator where $z_\nu = 1$.
Consider a left eigenvector $w^* A = z_\nu w^*$, and let $\xi_k := w^* x_k$. By~\eqref{eq:sys}, $\xi_k$ satisfies $\xi_{k+1} = z_\nu\xi_k + w^*Bu_k$.
Multiplying by $z_\nu^{-(k+1)}$ gives
  $z_\nu^{-(k+1)}\xi_{k+1} - z_\nu^{-k}\xi_k = z_\nu^{-1} w^*B\, u_k z_\nu^{-k}.$
Summing over one period, $k = 0,\dots,N-1$, the left-hand side becomes
\begin{equation*}
  \begin{aligned}
    \sum_{k=0}^{N-1}\big(z_\nu^{-(k+1)}\xi_{k+1} - z_\nu^{-k}\xi_k\big)
    = \sum_{k=1}^{N} z_\nu^{-k}\xi_k - \sum_{k=0}^{N-1} z_\nu^{-k}\xi_k 
    = z_\nu^{-N}\xi_{N} - \xi_0,
  \end{aligned}
\end{equation*}
while, by~\eqref{eq:beh-dft}, the right-hand side becomes
\begin{equation*}
  z_\nu^{-1} w^*B \sum_{k=0}^{N-1} u_k z_\nu^{-k} = z_\nu^{-1} w^*B\hat u_\nu.
\end{equation*}
With $z_\nu^{-N} = 1$, this yields
\begin{equation*}
  \xi_{N} - \xi_0 = z_\nu^{-1} w^*B\hat u_\nu.
\end{equation*}
Unless $w^*B\hat u_\nu = 0$, the input drives the mode at its own frequency, and no initial state closes the period.
Stacking $\gamma$ linearly independent left eigenvectors into $W$, these conditions read ${W^*B\hat u_\nu = 0}$.
These conditions are independent, because if there existed some $c\neq 0$ with $c^*W^*B = 0$, then the nonzero $Wc$ would be a left eigenvector with $(Wc)^*B = 0$, which would contradict controllability.
Hence only an $(m-\gamma)$-dimensional subspace of coefficients $\hat u_\nu$ is admissible.
Every right eigenvector $Av = z_\nu v$ yields the periodic free response $x_k = z_\nu^k v$ with output $z_\nu^k Cv\neq 0$, by observability, under zero input, so $\col(0,Cv)\in\Beh_\nu$.
These $\gamma$ free responses, independent by the same argument with observability, complete the $m$ dimensions of Lemma~\ref{lem:beh-decomposition}.
At such frequencies, the input is not free; $P(z_\nu)$ is undefined, but $\Ros(z_\nu)$ still describes $\Beh_\nu$.

\section{Cyclic Data and a Periodic Fundamental Lemma}\label{sec:data}
Since a period can be started at any phase, a cyclic shift of a compatible period-$N$ trajectory is again compatible.
For one period $\bu$, the circulant matrix
\begin{equation}
  \Circ(\bu) :=
  \begin{bmatrix}
    u_0 & u_1 & \cdots & u_{N-1} \\
    u_1 & u_2 & \cdots & u_0 \\
    \vdots & \vdots & & \vdots \\
    u_{N-1} & u_0 & \cdots & u_{N-2}
  \end{bmatrix}
\end{equation}
collects all its cyclic shifts as columns, with indices modulo $N$.
For the $l$ recorded trajectories $\col(\bu_i^\dd,\by_i^\dd)$, $i = 1,\dots,l$, define
\begin{equation}
  \Circ(U^\dd) := \begin{bmatrix}\Circ(\bu_1^\dd) & \cdots & \Circ(\bu_l^\dd)\end{bmatrix}\in\R^{mN\times lN},
\end{equation}
and $\Circ(Y^\dd)$ analogously.

\begin{definition}[Cyclic persistency of excitation]
  The data are called \emph{persistently exciting of period $N$} if
  \begin{equation}\label{eq:beh-pe}
    \rank\Hd = mN,
    \qquad
    \Hd := \begin{bmatrix}\Circ(U^\dd)\\ \Circ(Y^\dd)\end{bmatrix}.
  \end{equation}
\end{definition}

In the frequency domain, the data at $z_\nu$ are collected in
$\hat U_\nu^\dd := \begin{bmatrix}\hat u_{1,\nu}^\dd & \cdots & \hat u_{l,\nu}^\dd\end{bmatrix}\in\C^{m\times l}$,
and $\hat Y_\nu^\dd\in\C^{p\times l}$ analogously.
This leads to the following lemma.

\begin{lemma}[Cyclic data image]\label{lem:beh-data-image}
  Under Assumption~\ref{ass:sys}, the following hold:
  \begin{enumerate}
    \item $\im\Hd\subseteq\Beh_{N}$, with equality if and only if~\eqref{eq:beh-pe} holds;
    \item the rank decomposes over the sampled frequencies,
    \begin{equation}
      \rank\Hd = \sum_{\nu=0}^{N-1}\rank\begin{bmatrix}\hat U_\nu^\dd\\ \hat Y_\nu^\dd\end{bmatrix},
    \end{equation}
    and the same holds for $\Circ(U^\dd)$ and $\Circ(Y^\dd)$ separately;
    \item \eqref{eq:beh-pe} holds if and only if
    \begin{equation}\label{eq:beh-pe-freq}
      \rank\begin{bmatrix}\hat U_\nu^\dd\\ \hat Y_\nu^\dd\end{bmatrix} = m,
      \qquad \nu = 0,\dots,N-1.
    \end{equation}
  \end{enumerate}
\end{lemma}

\begin{proof}
  1.: Every column of $\Hd$ is a cyclic shift of a recorded compatible trajectory and hence lies in $\Beh_{N}$, which has dimension $mN$ by Lemma~\ref{lem:beh-decomposition}; hence $\im\Hd = \Beh_{N}$ if and only if $\rank\Hd = mN$. \\
  2.: Let $F_{N}\in\C^{N\times N}$ denote the DFT matrix with entries $(F_{N})_{\nu,k} = z_\nu^{-k}$, which is invertible with $F_{N}^{-1} = \overline{F}_{N}/N$, where $(\overline{F}_{N})_{\nu,s} = z_\nu^s$; see \citet[Section~5]{bamieh_discovering_2022}, where $F_{N} = W^*$ and $\overline{F}_{N} = W$.
  By~\eqref{eq:beh-dft}, $(F_{N}\otimes I_m)\bu = \col(\hat u_0,\dots,\hat u_{N-1})$.
  The $s$-th column of $\Circ(\bu_i^\dd)$ is the input period of experiment~$i$ shifted by $s$, whose DFT at $z_\nu$ is $z_\nu^s\hat u_{i,\nu}^\dd$ by~\eqref{eq:beh-shift} and $z_\nu^{N} = 1$. Hence
  \begin{equation*}
    (F_{N}\otimes I_m)\,\Circ(\bu_i^\dd) = D_i^u\,\overline{F}_{N},
    \qquad
    D_i^u := \diag\big(\hat u_{i,0}^\dd,\dots,\hat u_{i,N-1}^\dd\big),
  \end{equation*}
  where the $\nu$-th diagonal block of $D_i^u\in\C^{mN\times N}$ is the vector $\hat u_{i,\nu}^\dd\in\C^m$, and analogously $(F_{N}\otimes I_p)\,\Circ(\by_i^\dd) = D_i^y\,\overline{F}_{N}$.
    For $m = 1$, this is the DFT diagonalization of circulant matrices \citep[Equation~(5.2)]{bamieh_discovering_2022}, with the columns reversed since our $\Circ$ has entries $u_{k+s}$ instead of $u_{k-s}$.
  Concatenating the $l$ experiments, the common right factor can be pulled out,
  \begin{equation*}
    \begin{bmatrix} F_{N}\otimes I_m & 0 \\ 0 & F_{N}\otimes I_p \end{bmatrix}
    \Hd
    =
    \begin{bmatrix} D_1^u & \cdots & D_l^u \\ D_1^y & \cdots & D_l^y \end{bmatrix}
    \big(I_l\otimes\overline{F}_{N}\big).
  \end{equation*}
  Both outer factors are invertible, so $\rank\Hd$ equals the rank of the middle matrix.
  Each of its columns is nonzero only in the rows of a single frequency $\nu$, and the columns of frequency $\nu$ are $\col(\hat u_{i,\nu}^\dd,\hat y_{i,\nu}^\dd)$, $i = 1,\dots,l$, i.e., the columns of $\col(\hat U_\nu^\dd,\hat Y_\nu^\dd)$.
  As columns of different frequencies have disjoint supports, the column space of the middle matrix is the direct sum of these column spaces, and the ranks add up.
  Since $\Hd$ is real, its rank is the same over $\R$ and $\C$.
  The same argument applies to $\begin{bmatrix}D_1^u & \cdots & D_l^u\end{bmatrix}$ and $\begin{bmatrix}D_1^y & \cdots & D_l^y\end{bmatrix}$ separately. \\
  3.: Each recorded trajectory $\col(\bu_i^\dd,\by_i^\dd)$ is compatible, so by Lemma~\ref{lem:beh-decomposition}, $\col(\hat u_{i,\nu}^\dd,\hat y_{i,\nu}^\dd)\in\Beh_\nu$ for all $i$ and $\nu$.
  Hence the columns of each matrix in~\eqref{eq:beh-pe-freq} lie in $\Beh_\nu$, which has dimension $m$, so each summand in 2.\ is at most $m$.
  The sum equals $mN$ if and only if every summand equals $m$.
\end{proof}

Since the matrices in~\eqref{eq:beh-pe-freq} have $l$ columns, $l\geq m$ experiments are necessary, all recorded for exactly the period $N$.
If $z_\nu$ is not a pole, the first block row of~\eqref{eq:beh-rosenbrock} gives $\hat x_\nu = (z_\nu I - A)^{-1}B\hat u_\nu$ and hence $\hat y_\nu = P(z_\nu)\hat u_\nu$.
The data then satisfy $\hat Y_\nu^\dd = P(z_\nu)\hat U_\nu^\dd$, so $\rank\col(\hat U_\nu^\dd,\hat Y_\nu^\dd) = \rank\hat U_\nu^\dd$, and~\eqref{eq:beh-pe-freq} reduces at $z_\nu$ to the input-only condition $\rank\hat U_\nu^\dd = m$.
If $z_\nu$ is a pole with geometric multiplicity $\gamma$, Section~\ref{sec:poles} gives $\rank\hat U_\nu^\dd\leq m-\gamma$ for any compatible data, and the $\gamma$ free responses appear only in $\hat Y_\nu^\dd$.

\begin{example}[Integrator]\label{ex:integrator}
  Consider $x_{k+1} = x_k + u_k$, $y_k = x_k$, with $N = 2$, so that $m = 1$ and $\dim\Beh_2 = 2$.
  The closing condition requires $u_0 + u_1 = 0$, so every admissible input period is a multiple of $\col(1,-1)$, and $\rank\mathcal{C}_2(U^\dd)\leq 1$ for any data.
  Input-only persistency of excitation is impossible.
  The missing direction is the constant output $\col(c,c)$, $c\in\R$, produced by zero input.

    Take one experiment with $\bu^\dd = \col(1,-1)$.
  Started at $x_0 = 0$, it yields $\by^\dd = \col(0,1)$ and $\mathcal{H}_2 = \left[\begin{smallmatrix} 1 & -1 & 0 & 1 \\ -1 & 1 & 1 & 0 \end{smallmatrix}\right]^\top$, which has rank $2$, so~\eqref{eq:beh-pe} holds.
  Started at $x_0 = -1/2$ instead, it yields $\by^\dd = \col(-1/2,1/2)$, and $\mathcal{H}_2$ has rank $1$.
  The input data are identical, but only the first data set spans $\Beh_2$: its output has nonzero mean, set by the initial state or, in closed loop, by a reference with nonzero mean, so $\hat y_0^\dd \neq 0$ and the constant output direction is excited.
\end{example}

Lemma~\ref{lem:beh-data-image} leads to our first main result, a periodic counterpart of Willems' fundamental lemma \citep{willems_note_2005}.

\begin{theorem}[Periodic fundamental lemma]\label{thm:beh-characterization}
  Let Assumption~\ref{ass:sys} and~\eqref{eq:beh-pe} hold.
  Then a candidate pair $\col(\bu,\by)\in\R^{(m+p)N}$ is a compatible period-$N$ trajectory of~\eqref{eq:sys} if and only if there exists $g\in\R^{lN}$ such that
  \begin{equation}
    \begin{bmatrix}\bu\\ \by\end{bmatrix} = \Hd\, g .
  \end{equation}
\end{theorem}

\begin{proof}
  This is the equality $\im\Hd = \Beh_{N}$ of Lemma~\ref{lem:beh-data-image}.
\end{proof}

\subsection{Comparison with existing excitation conditions}
Condition~\eqref{eq:beh-pe} is the periodic counterpart of \citet[Corollary~21]{markovsky_identifiability_2023}, by which a Hankel matrix of data spans the restricted behavior of length $L$, for $L$ larger than the lag, if and only if its rank equals $mL+n$; here, $mN$ replaces $mL+n$, with no lower bound on $N$.
Hankel matrices of $N$-periodic data cannot meet the latter condition for windows of length $N$, since every such window is a cyclic shift of one period, so their rank is at most $mN < mN+n$: periodic data contain no transients, and $\Beh_{N}$ is the largest set they can span.
Unlike the sufficient input-only condition of \citet{meijer_frequency-domain_2023}, condition~\eqref{eq:beh-pe} is also necessary and, as Example~\ref{ex:integrator} shows, can hold at poles, where no input-only condition can.

\section{Exact Input Reconstruction under Known Periodicity}\label{sec:reconstruction}
We now solve Problem~\ref{prob:dd-periodic}. Under~\eqref{eq:beh-pe}, the recorded trajectories replace the model by Theorem~\ref{thm:beh-characterization}, since they span all compatible trajectories; our second main result then states when the input component of this representation is unique.

\begin{theorem}[Exact reconstruction of a known period]\label{thm:beh-reconstruction}
  Let Assumption~\ref{ass:sys} and~\eqref{eq:beh-pe} hold.
  The input period $\bu$ of every compatible trajectory $\col(\bu,\by)\in\Beh_{N}$ is uniquely determined by its output period $\by$ through the data equations
  \begin{equation}
    \by = \Circ(Y^\dd)\, g,
    \qquad
    \bu = \Circ(U^\dd)\, g,
  \end{equation}
  i.e., $\bu$ is the same for every $g$ solving the first equation, if and only if~\eqref{eq:sys} has no invariant zero at the sampled frequencies,
  \begin{equation}\label{eq:beh-rosenbrock-rank}
    \rank\Ros(z_\nu) = n + m,
    \qquad \nu = 0,\dots,N-1.
  \end{equation}
  This condition is verifiable from data, as it is equivalent to $\rank\Circ(Y^\dd) = mN$, or to $\rank\hat Y_\nu^\dd = m$ for all $\nu$.
  In this case,
  \begin{equation}\label{eq:beh-reconstruction}
    \bu = \Circ(U^\dd)\,\Circ(Y^\dd)^\dagger\,\by .
  \end{equation}
\end{theorem}

\begin{proof}
  Since $\im\Hd = \Beh_{N}$ by Theorem~\ref{thm:beh-characterization}, every compatible $\col(\bu,\by)$ satisfies the data equations for some $g$.
  Any two solutions $g, g'$ of $\by = \Circ(Y^\dd)g$ differ by $h := g - g'\in\ker\Circ(Y^\dd)$, and the corresponding inputs differ by $\Circ(U^\dd)h$.
  Hence $\bu$ is the same for all solutions if and only if $\Circ(U^\dd)h = 0$ for every $h\in\ker\Circ(Y^\dd)$, i.e., $\ker\Circ(Y^\dd)\subseteq\ker\Circ(U^\dd)$.
  As $\Hd$ stacks both, $\ker\Hd = \ker\Circ(U^\dd)\cap\ker\Circ(Y^\dd)$, so this inclusion holds if and only if $\ker\Circ(Y^\dd) = \ker\Hd$.
  As both have $lN$ columns, this is, by~\eqref{eq:beh-pe}, equivalent to $\rank\Circ(Y^\dd) = \rank\Hd = mN$.
  By Lemma~\ref{lem:beh-data-image}, $\rank\Circ(Y^\dd) = \sum_\nu\rank\hat Y_\nu^\dd$. By~\eqref{eq:beh-pe-freq}, each summand satisfies $\rank\hat Y_\nu^\dd\leq\rank\col(\hat U_\nu^\dd,\hat Y_\nu^\dd) = m$.
  Thus $\rank\Circ(Y^\dd) = mN$ if and only if $\rank\hat Y_\nu^\dd = m$ for all $\nu$.

  Now, fix $\nu$. Since the columns of $\col(\hat U_\nu^\dd,\hat Y_\nu^\dd)$ span the $m$-dimensional $\Beh_\nu$ by~\eqref{eq:beh-pe-freq} and Lemmas~\ref{lem:beh-decomposition} and~\ref{lem:beh-data-image}, $\rank\hat Y_\nu^\dd < m$ if and only if $\Beh_\nu$ contains some $\col(\hat u,0)$ with $\hat u\neq 0$, i.e., a nonzero input at $z_\nu$ that produces no output.
  By~\eqref{eq:beh-rosenbrock}, this means $\Ros(z_\nu)\col(\hat x,\hat u) = 0$ for some $\hat x$.
  As $\hat u = 0$ forces $\hat x = 0$ by observability, every nonzero kernel vector of $\Ros(z_\nu)$ has $\hat u\neq 0$, so such an input exists if and only if $\rank\Ros(z_\nu) < n+m$, i.e., since $n+m$ is the normal rank of $\Ros$ by left-invertibility, $z_\nu$ is an invariant zero.
  Since $\by\in\im\Circ(Y^\dd)$, the vector $g = \Circ(Y^\dd)^\dagger\by$ solves $\by = \Circ(Y^\dd)g$, and as $\bu$ does not depend on the choice of $g$, this gives~\eqref{eq:beh-reconstruction}.
\end{proof}

\begin{remark}
    Note that $\rank\Circ(Y^\dd) = mN$ alone already implies~\eqref{eq:beh-pe} and hence certifies both persistency of excitation and the absence of zeros at the sampled frequencies.
\end{remark}

Exact known-period inversion fails if and only if a zero lies exactly at one of the $N$ sampled frequencies.
At every sampled frequency that is not a pole, $\hat x_\nu = (z_\nu I - A)^{-1}B\hat u_\nu$ and $\hat y_\nu = P(z_\nu)\hat u_\nu$, as shown in Section~\ref{sec:data}.
Hence $\Ros(z_\nu)\col(\hat x,\hat u) = 0$ if and only if $P(z_\nu)\hat u = 0$ with this $\hat x$, so $\rank\Ros(z_\nu) = n + \rank P(z_\nu)$, and~\eqref{eq:beh-rosenbrock-rank} reduces to $\rank P(z_\nu) = m$.
At a pole, $P(z_\nu)$ is undefined, but~\eqref{eq:beh-rosenbrock-rank} remains meaningful.

Since $z = 1$ is sampled for every $N$, a zero there obstructs reconstruction for every period.
Zeros away from the sampled frequencies, stable or not, pose no obstruction, as knowing the period restricts the input to the sampled frequencies.
At a sampled frequency near a zero, however, the system barely transmits the input and reconstruction is ill-conditioned, so as $N$ grows and the sampled frequencies approach every zero on $\T$, the obstruction of Proposition~\ref{prop:unit-circle} reappears, as ill-conditioning or nonuniqueness.

\subsection{Frequency-wise implementation}
  Under the conditions of Theorem~\ref{thm:beh-reconstruction}, the reconstruction decouples over the $N$ frequencies as $\hat u_\nu = \hat U_\nu^\dd\,(\hat Y_\nu^\dd)^\dagger\,\hat y_\nu$, $\nu = 0,\dots,N-1$,
  since $\col(\hat u_\nu,\hat y_\nu)\in\Beh_\nu = \im\left[\begin{smallmatrix}\hat U_\nu^\dd\\ \hat Y_\nu^\dd\end{smallmatrix}\right]$ and $\rank\hat Y_\nu^\dd = m$.
  This requires one FFT of the measured output $\by$ to obtain $\hat y_\nu$, the $N$ pseudo-inverses of the $p\times l$ matrices $\hat Y_\nu^\dd$, whose size does not depend on $N$ and which are computed once from the FFTs of the recorded periods, and one inverse FFT to recover $\bu$ from $\hat u_\nu$.
  Only about half of the pseudo-inverses are needed, since, for real data, the coefficients at $z_\nu$ and $\overline{z_\nu}$ are complex conjugates.
  The total cost in the frequency-domain thus grows slower than the pseudo-inverse of the $pN\times lN$ matrix $\Circ(Y^\dd)$ in time-domain.
  Moreover, only the $l$ recorded periods must be stored instead of the $lN$ shifts in $\Hd$.

\section{Conclusion}\label{sec:conclusion}

In this paper, we studied data-driven input reconstruction for discrete-time LTI systems with periodic signals of known period.
The periodic behavior decomposes over the $N$ sampled frequencies of the DFT, and a periodic fundamental lemma shows that cyclic shifts of recorded periods span it if and only if a joint input-output rank condition holds, valid also with poles at the sampled frequencies.
One input period is then determined exactly by one output period if and only if no invariant zero lies at a sampled frequency, which is verifiable from data, with an FFT-based reconstruction.

With a known period, the requirement thus relaxes from no zero on the unit circle, needed even with preview, to no zero at the $N$ sampled frequencies.
Hence, persistent zero-dynamics attacks that repeat with a known period are reconstructed exactly. 
Future work will address noisy data, where the rank conditions need to be replaced by conditions on the smallest singular values and averaging over periods reduces noise, and unknown or uncertain periods.

\section*{Use of AI Tools}
The authors used the AI assistant Claude (Anthropic) during the preparation of this paper, to reason about and discuss the theoretical results, to check derivations, to search and compare the related literature, and to assist with writing and typesetting. All content was reviewed and verified by the authors, who take full responsibility for this paper.

\bibliography{MyLibrary}

@book{axler_linear_2015,
  title = {Linear {{Algebra Done Right}}},
  author = {Axler, Sheldon},
  year = 2015,
  series = {Undergraduate {{Texts}} in {{Mathematics}}},
  edition = {3},
  publisher = {Springer International Publishing},
  address = {Cham},
  doi = {10.1007/978-3-319-11080-6},
  copyright = {https://www.springernature.com/gp/researchers/text-and-data-mining},
  isbn = {978-3-319-11079-0 978-3-319-11080-6},
  langid = {english}
}

@misc{bamieh_discovering_2022,
  title = {Discovering {{Transforms}}: {{A Tutorial}} on {{Circulant Matrices}}, {{Circular Convolution}}, and the {{Discrete Fourier Transform}}},
  shorttitle = {Discovering {{Transforms}}},
  author = {Bamieh, Bassam},
  year = 2022,
  month = apr,
  number = {arXiv:1805.05533},
  eprint = {1805.05533},
  primaryclass = {eess.SP},
  publisher = {arXiv},
  doi = {10.48550/arXiv.1805.05533},
  archiveprefix = {arXiv},
  langid = {english}
}

@misc{breukelman_data-driven_2026,
  title = {Data-{{Driven Unknown Input Reconstruction}} for {{MIMO Systems}} with {{Convergence Guarantees}}},
  author = {Breukelman, Enno and Shinohara, Takumi and Lee, Joowon and Sandberg, Henrik},
  year = 2026,
  month = sep,
  number = {arXiv:2604.08018v2},
  eprint = {2604.08018v2},
  primaryclass = {eess.SY},
  publisher = {arXiv},
  doi = {10.48550/arXiv.2604.08018},
  archiveprefix = {arXiv}
}

@article{celi_data-driven_2022,
  title = {Data-{{Driven Meets Geometric Control}}: {{Zero Dynamics}}, {{Subspace Stabilization}}, and {{Malicious Attacks}}},
  shorttitle = {Data-{{Driven Meets Geometric Control}}},
  author = {Celi, Federico and Pasqualetti, Fabio},
  year = 2022,
  journal = {IEEE Control Systems Letters},
  volume = {6},
  pages = {2569--2574},
  issn = {2475-1456},
  doi = {10.1109/LCSYS.2022.3170866},
  copyright = {https://ieeexplore.ieee.org/Xplorehelp/downloads/license-information/IEEE.html},
  langid = {english}
}

@article{chauvin_periodic_2012,
  title = {Periodic Inputs Reconstruction of Partially Measured Linear Periodic Systems},
  author = {Chauvin, Jonathan and Petit, Nicolas},
  year = 2012,
  month = jul,
  journal = {Automatica},
  volume = {48},
  number = {7},
  pages = {1467--1472},
  issn = {00051098},
  doi = {10.1016/j.automatica.2012.05.020},
  copyright = {https://www.elsevier.com/tdm/userlicense/1.0/},
  langid = {english}
}

@inproceedings{damato_adaptive_2012,
  title = {Adaptive Forward-Propagating Input Reconstruction for Nonminimum-Phase Systems},
  booktitle = {2012 {{American Control Conference}} ({{ACC}})},
  author = {D'Amato, A. M. and Bernstein, D. S.},
  year = 2012,
  month = jun,
  pages = {598--603},
  publisher = {IEEE},
  address = {Montreal, QC},
  doi = {10.1109/ACC.2012.6315126},
  isbn = {978-1-4577-1096-4 978-1-4577-1095-7 978-1-4577-1094-0 978-1-4673-2102-0}
}

@article{de_rozario_data-driven_2019,
  title = {Data-Driven Iterative Inversion-Based Control: {{Achieving}} Robustness through Nonlinear Learning},
  shorttitle = {Data-Driven Iterative Inversion-Based Control},
  author = {De Rozario, Robin and Oomen, Tom},
  year = 2019,
  month = sep,
  journal = {Automatica},
  volume = {107},
  pages = {342--352},
  issn = {00051098},
  doi = {10.1016/j.automatica.2019.05.062},
  langid = {english}
}

@article{disaro_data-driven_2024,
  title = {Data-{{Driven Reduced-Order Unknown-Input Observers}}},
  author = {Disar{\`o}, Giorgia and Valcher, Maria Elena},
  year = 2024,
  month = nov,
  journal = {European Journal of Control},
  volume = {80},
  pages = {101034},
  issn = {09473580},
  doi = {10.1016/j.ejcon.2024.101034},
  langid = {english}
}

@inproceedings{eun_data-driven_2023,
  title = {Data-{{Driven Inverse}} of {{Linear Systems}} and {{Application}} to {{Disturbance Observers}}},
  booktitle = {2023 {{American Control Conference}} ({{ACC}})},
  author = {Eun, Yongsoon and Lee, Jaeho and Shim, Hyungbo},
  year = 2023,
  month = may,
  pages = {2806--2811},
  publisher = {IEEE},
  address = {San Diego, CA, USA},
  doi = {10.23919/ACC55779.2023.10156256},
  copyright = {https://doi.org/10.15223/policy-029},
  isbn = {979-8-3503-2806-6}
}

@article{fattore_data-driven_2026,
  title = {Data-{{Driven Methods}} for {{Dead-Beat Estimation}} of {{Actuator Faults}}},
  author = {Fattore, Giulio and Valcher, Maria Elena},
  year = 2026,
  month = apr,
  journal = {IEEE Transactions on Automatic Control},
  volume = {71},
  number = {4},
  pages = {2229--2241},
  issn = {0018-9286, 1558-2523, 2334-3303},
  doi = {10.1109/TAC.2025.3620535},
  copyright = {https://ieeexplore.ieee.org/Xplorehelp/downloads/license-information/IEEE.html},
  langid = {english}
}

@inproceedings{kanellopoulos_persistent_2026,
  title = {Persistent Zero-Dynamics Attacks via a Switching-Based Scheme},
  booktitle = {To Appear in: {{IFAC World Congress}} 2026},
  author = {Kanellopoulos, Aris and Ishii, Hideaki and Sandberg, Henrik},
  year = 2026,
  address = {Busan, Republic of Korea},
  langid = {english}
}

@article{macfarlane_poles_1976,
  title = {Poles and Zeros of Linear Multivariable Systems : A Survey of the Algebraic, Geometric and Complex-Variable Theory},
  shorttitle = {Poles and Zeros of Linear Multivariable Systems},
  author = {Macfarlane, A. G. J. and Karcanias, N.},
  year = 1976,
  month = jul,
  journal = {International Journal of Control},
  volume = {24},
  number = {1},
  pages = {33--74},
  issn = {0020-7179, 1366-5820},
  doi = {10.1080/00207177608932805},
  langid = {english}
}

@article{markovsky_identifiability_2023,
  title = {Identifiability in the {{Behavioral Setting}}},
  author = {Markovsky, Ivan and D{\"o}rfler, Florian},
  year = 2023,
  month = mar,
  journal = {IEEE Transactions on Automatic Control},
  volume = {68},
  number = {3},
  pages = {1667--1677},
  issn = {0018-9286, 1558-2523, 2334-3303},
  doi = {10.1109/TAC.2022.3209954},
  copyright = {https://ieeexplore.ieee.org/Xplorehelp/downloads/license-information/IEEE.html}
}

@misc{meijer_frequency-domain_2023,
  title = {A {{Frequency-Domain Version}} of {{Willems}}' {{Fundamental Lemma}}},
  author = {Meijer, T. J. and Nouwens, S. A. N. and Dolk, V. S. and Heemels, W. P. M. H.},
  year = 2023,
  month = nov,
  number = {arXiv:2311.15284},
  eprint = {2311.15284},
  primaryclass = {eess.SY},
  publisher = {arXiv},
  doi = {10.48550/arXiv.2311.15284},
  archiveprefix = {arXiv},
  langid = {english}
}

@misc{meijer_frequency-domain_2026,
  title = {From a {{Frequency-Domain Willems}}' {{Lemma}} to {{Data-Driven Predictive Control}}},
  author = {Meijer, T. J. and Scheres, K. J. A. and Nouwens, S. A. N. and Dolk, V. S. and Heemels, W. P. M. H.},
  year = 2026,
  month = feb,
  number = {arXiv:2501.19390},
  eprint = {2501.19390},
  primaryclass = {math.OC},
  publisher = {arXiv},
  doi = {10.48550/arXiv.2501.19390},
  archiveprefix = {arXiv},
  langid = {english}
}

@inproceedings{mishra_data-driven_2023,
  title = {A {{Data-Driven Approach}} to {{System Invertibility}} and {{Input Reconstruction}}},
  booktitle = {2023 62nd {{IEEE Conference}} on {{Decision}} and {{Control}} ({{CDC}})},
  author = {Mishra, Vikas Kumar and Iannelli, Andrea and Bajcinca, Naim},
  year = 2023,
  month = dec,
  pages = {671--676},
  publisher = {IEEE},
  address = {Singapore, Singapore},
  doi = {10.1109/CDC49753.2023.10384176},
  copyright = {https://doi.org/10.15223/policy-029},
  isbn = {979-8-3503-0124-3}
}

@article{moylan_stable_1977,
  title = {Stable Inversion of Linear Systems},
  author = {Moylan, P.},
  year = 1977,
  month = feb,
  journal = {IEEE Transactions on Automatic Control},
  volume = {22},
  number = {1},
  pages = {74--78},
  issn = {0018-9286},
  doi = {10.1109/TAC.1977.1101430},
  langid = {english}
}

@article{naderi_unbiased_2019,
  title = {Unbiased Inversion-based Fault Estimation of Systems with Non-minimum Phase Fault-to-output Dynamics},
  author = {Naderi, Esmaeil and Khorasani, Khashayar},
  year = 2019,
  month = jul,
  journal = {IET Control Theory \& Applications},
  volume = {13},
  number = {11},
  pages = {1629--1638},
  issn = {1751-8644, 1751-8652},
  doi = {10.1049/iet-cta.2018.6278},
  langid = {english}
}

@article{pasqualetti_attack_2013,
  title = {Attack {{Detection}} and {{Identification}} in {{Cyber-Physical Systems}}},
  author = {Pasqualetti, Fabio and Dorfler, Florian and Bullo, Francesco},
  year = 2013,
  month = nov,
  journal = {IEEE Transactions on Automatic Control},
  volume = {58},
  number = {11},
  pages = {2715--2729},
  issn = {0018-9286, 1558-2523},
  doi = {10.1109/TAC.2013.2266831},
  langid = {english}
}

@book{pintelon_system_2012,
  title = {System {{Identification}}: {{A Frequency Domain Approach}}},
  shorttitle = {System Identification},
  author = {Pintelon, Rik and Schoukens, Johan},
  year = 2012,
  edition = {2},
  publisher = {IEEE Press},
  address = {Piscataway, NJ},
  doi = {10.1002/9781118287422},
  isbn = {978-0-470-64037-1},
  langid = {english}
}

@article{sain_invertibility_1969,
  title = {Invertibility of Linear Time-Invariant Dynamical Systems},
  author = {Sain, M. and Massey, J.},
  year = 1969,
  month = apr,
  journal = {IEEE Transactions on Automatic Control},
  volume = {14},
  number = {2},
  pages = {141--149},
  issn = {0018-9286},
  doi = {10.1109/TAC.1969.1099133},
  copyright = {https://ieeexplore.ieee.org/Xplorehelp/downloads/license-information/IEEE.html},
  langid = {english}
}

@article{sanjeevini_minimal-delay_2019,
  title = {Minimal-Delay {{FIR}} Delayed Left Inverses for Systems with Zero Nonzero Zeros},
  author = {Sanjeevini, Sneha and Bernstein, Dennis S.},
  year = 2019,
  month = nov,
  journal = {Systems \& Control Letters},
  volume = {133},
  pages = {104552},
  issn = {01676911},
  doi = {10.1016/j.sysconle.2019.104552},
  langid = {english}
}

@inproceedings{teixeira_attack_2012,
  title = {Attack Models and Scenarios for Networked Control Systems},
  booktitle = {Proceedings of the 1st International Conference on {{High Confidence Networked Systems}}},
  author = {Teixeira, Andr{\'e} and P{\'e}rez, Daniel and Sandberg, Henrik and Johansson, Karl Henrik},
  year = 2012,
  month = apr,
  pages = {55--64},
  publisher = {ACM},
  address = {Beijing, China},
  doi = {10.1145/2185505.2185515},
  isbn = {978-1-4503-1263-9},
  langid = {english}
}

@article{van_waarde_willems_2020,
  title = {Willems' {{Fundamental Lemma}} for {{State-Space Systems}} and {{Its Extension}} to {{Multiple Datasets}}},
  author = {Van Waarde, Henk J. and De Persis, Claudio and Camlibel, M. Kanat and Tesi, Pietro},
  year = 2020,
  month = jul,
  journal = {IEEE Control Systems Letters},
  volume = {4},
  number = {3},
  pages = {602--607},
  issn = {2475-1456},
  doi = {10.1109/LCSYS.2020.2986991},
  copyright = {https://ieeexplore.ieee.org/Xplorehelp/downloads/license-information/IEEE.html}
}

@article{willems_note_2005,
  title = {A Note on Persistency of Excitation},
  author = {Willems, Jan C. and Rapisarda, Paolo and Markovsky, Ivan and De Moor, Bart L.M.},
  year = 2005,
  month = apr,
  journal = {Systems \& Control Letters},
  volume = {54},
  number = {4},
  pages = {325--329},
  issn = {01676911},
  doi = {10.1016/j.sysconle.2004.09.003},
  copyright = {https://www.elsevier.com/tdm/userlicense/1.0/},
  langid = {english}
}

@article{zou_preview-based_1999,
  title = {Preview-{{Based Stable-Inversion}} for {{Output Tracking}} of {{Linear Systems}}},
  author = {Zou, Qingze and Devasia, Santosh},
  year = 1999,
  month = dec,
  journal = {Journal of Dynamic Systems, Measurement, and Control},
  volume = {121},
  number = {4},
  pages = {625--630},
  issn = {0022-0434, 1528-9028},
  doi = {10.1115/1.2802526},
  langid = {english}
}

\end{document}